\documentclass[aps,pre,
superscriptaddress,groupedaddress,showpacs]{revtex4}
\usepackage{graphicx,epsf}
\usepackage{hyperref}
\usepackage{xcolor}
\usepackage{psfrag}
\usepackage{amsmath}
\usepackage{amssymb}
\usepackage{psfrag}
\usepackage[english]{babel}
\usepackage[title]{appendix}
\begin{document}
%----------------------------------------------------------------------------
%                              TITLE
%----------------------------------------------------------------------------
\title{Polydispersity manifestation on conformational properties of star polymers}
%----------------------------------------------------------------------------
%                              AUTHORS revtex4-style
%----------------------------------------------------------------------------
\author{O. Kalyuzhnyi}
\affiliation{Yukhnovskii Institute for Condensed Matter Physics of the National Academy of Sciences of Ukraine, 1 Svientsitskii Str., UA-79011 Lviv, Ukraine}
\author{K. Haydukivska}
%\email[]{E-mail:  wja4eslawa@icmp.lviv.ua}
\affiliation{Yukhnovskii Institute for Condensed Matter Physics of the National Academy of Sciences of Ukraine, 1 Svientsitskii Str., UA-79011 Lviv, Ukraine}

%----------------------------------------------------------------------------
%                             ABSTRACT
%----------------------------------------------------------------------------
\begin{abstract}
We study the influence of arm-length polydispersity on conformational properties of star-shaped polymers, focusing on the size ratio $g_c$ and asphericity $A_d$. The molecular weight (number of monomers) for each of the arms is sampled from the Schulz–Zimm distribution, characterized by the dispersity parameter $k$ ($\text{PDI} = 1 + 1/k$). We use the continuous chain model approach as well as three distinct simulation methods: lattice Monte Carlo (MC), coarse-grained molecular dynamics (MD), and dissipative particle dynamics (DPD) in order to test whether conformational universality holds in the presence of polydispersity. We find that all methods used are in good quantitative agreement with one another. Our results demonstrate that  polydispersity leads to the increase of both the relative size of the polymer and conformational asymmetry, with a stronger effect for stars with a larger number of arms $f$.
\end{abstract}
\pacs{36.20.-r, 36.20.Ey, 64.60.ae}
\date{\today}
\maketitle

\section{Introduction}

Polydispersity in polymer synthesis can be both a desirable and undesirable effect, as it is affecting the physical properties of the polymer system. For example, in polymer melts, polydispersity leads to a broader relaxation spectrum\cite{ye2005, steeman1998}, increased zero-shear viscosity, and an early onset of shear-thinning\cite{Munstedt10,Diaz2018}. In the case of polymer solutions in strong extensional flow, polydispersity leads to alteration of  the elastocapillary stress balance \cite{Calabrese2025} and significant lowering of  the minimum polymer concentration needed for fiber spinnability \cite{palangetic2014}. Thus, in modern days chemists are attempting to create new materials by controlling the distribution of molecular weight in the sample\cite{Whitfield2019}. In polymer brushes, such control allows for independent tuning of bacterial detachment without changing their attachment properties\cite{yadav2017} due to its nonparabolic density profile with enhanced swelling actuation when submerged into solvent\cite{barbey2009,devos2009}.

The polydispersity of chains length arises from the stochastic nature of polymerization and differences in the growth of individual chains. Even an ideal living polymerization with rapid initiation yields chains of slightly different lengths, commonly described by Poisson statistics \cite{Weiss2015}. Additional broadening can result from delayed or inefficient initiation, irreversible chain transfer and termination, and exchange between active and dormant chains that is insufficiently fast relative to propagation \cite{Wilding2023, Zhang2012}. As a consequence, in star-shaped polymers these processes can produce arms of different lengths, despite identical arm chemistry and a fixed number of reactive sites.

Star-shaped polymers are commonly synthesized using core-first, coupling-onto, and arm-first approaches \cite{Zhang2012, Buss2018, Ferreira2011}. Depending on the synthesis route, structural heterogeneity may arise from differences in initiation and chain growth, the length distribution of preformed arms, or incomplete coupling and steric hindrance during assembly \cite{Zhang2012, Buss2018, Ferreira2011}. Although these methods can yield well-defined star polymers with narrow molar-mass distributions, the uniformity of arm lengths and arm number depends on the synthesis conditions. 

The theoretical description of a polymer system with polydispercity traces back to the works of Bruno Zimm\cite{Zimm48_1}. In his work he studied the influence of polydispersity on static light scattering measurements and used the distribution known today as the Schulz–Zimm distribution:
\begin{equation}
    P(M) = \frac{k^k M^{k-1} {\rm e}^{-kM/M_n}}{M_n^k\Gamma(k)}\label{SZ}
\end{equation}
When Eq.~(\ref{SZ}) is applied to the arms of a star, $M$ denotes
the molar mass of an individual arm and $M_n$ the number-average
arm molar mass. At fixed $M_n$, decreasing $k$ broadens the
distribution of arm lengths. In the limit $k\to\infty$, all arms
have the same length. We used this assumption in our earlier studies
of stars~\cite{Kalyuzhnyi2019} and of pom-pom polymers with equal or
unequal numbers of arms at the two ends of the backbone
\cite{Haydukivska2021,Kaluzhniy22}.

Theoretical analysis of the influence of polydispersity is commonly done using the above-mentioned distribution, and other studies are considering lognormal, bimodal, or Flory-Schultz distribution or even consider multiple distributions in one study. These distributions have been used in both numerical approaches, like  non-equilibrium molecular dynamics simulations, as well as self-consistent field theory. 

Notably, most of the studies were focused on melts or dense solutions of linear polymers. And when talking about branched architectures and arm length polydispersity, it is appropriate to start from the work of Zimm and Stockmayer, where expressions for the gyration radius of an ideal star-shaped polymer were calculated in general form with each arm of different length:
\begin{equation}
    \langle R_g^2 \rangle = \frac{1}{2N^2} \sum_{i,j=1}^N(\vec{r_i}-\vec{r_j})^2= \sum_{i=1}^f (\ldots) 
    \label{rg}
\end{equation}
here $f$ is the number of arms, $N_i$ the number of monomers in the $i$th arm, and $N$ the total number of monomers in a star-shaped molecule. Notably, the averaging with a distribution was not done in this paper; however, the universal size ratio 
\begin{equation}
g_c = \frac{\langle R_g^2 \rangle_{star}}{\langle R_g^2 \rangle_{chain}}\label{g_c}
\end{equation}
allowing the comparison of the sizes of two molecules of the same mass but different architecture
was introduced here. 

The size ratio $g_c$ measures how compact a star polymer is relative
to a linear chain of the same molecular weight. For stars with arms
of equal length in a good solvent, $g_c$ decreases as the number of
arms increases. These stars also become more nearly spherical on
average~\cite{Kalyuzhnyi2019}. At fixed $f$, the degree of contraction
depends on how the monomers are distributed among the arms. For
example, light-scattering measurements on six-arm polystyrene stars
gave a larger $g_c$ for stars with one long arm and five short arms
than for stars with six long arms~\cite{Jackson1995}. While $g_c$
characterizes the effect of arm-length polydispersity on the overall
size of the star, the asphericity $A_d$ measures how far its
conformations depart from spherical symmetry. 

In the present work we examine the effect of arm-length polydispersity on the conformational properties of star-shaped homopolymers with a fixed number of arms. 
Within the continuous chain model, we estimate $g_c$ for a given
set of arm lengths and average these estimates numerically over the
Schulz-Zimm distribution. We compare the resulting values with
those obtained from lattice Monte Carlo, bead-spring molecular
dynamics, and dissipative particle dynamics simulations. From the
simulated conformations we also determine the mean asphericity.
Since both observables are dimensionless, we can compare their
dependence on $k$ across models with different microscopic length
scales. We start by introducing a wide range of methods used in this study, followed by discussion of the results, namely the behavior of size ratio (\ref{g_c}) and asphericity. Finally, we make closing remarks in conclusions. 

\section{Models and Methods}

\subsection{Continuous chain model}
In the continuous chain model, polymer is described as a trajectory of length $L$ parametrized by radius vector $\vec{r}(s)$ with $s$ changing from $0$ to $L$. The probability to find a trajectory is $P = e^{-H}/\int d\vec{r}e^{-H}$ where $H$ is\cite{desCloiseaux}:
\begin{equation}
    H=\frac{1}{2}\int_0^L ds \left(\frac{d\vec{r}(s)}{ds}\right)^2+u_0 \int_0^L \int_0^s ds\,dz\,\delta(\vec{r}(s)-\vec{r}(z))
\label{H}
\end{equation}
the first term describes connectivity, and the second excluded volume interaction with the coupling constant $u_0$. 

The star architecture within this model is defined by introducing the starting point of each arm from the origin in the definition of the partition function:
\begin{equation}
    Z = \frac{1}{Z_0} \int D\vec{r} \prod_{i=1}^f \delta(\vec{r_i}(0)) {\rm e}^{-H}
\end{equation}
here $Z_0$ is a partition function of the trajectory without excluded volume interaction. 

Polydispersity in this model is introduced by having each arm of the star be of a different length $L_i$. The probability of having an arm of a given length is defined by the Schulz–Zimm distribution:
\begin{equation}
    P(x) = \frac{k^k x^{k-1} {\rm e}^{-kx}}{\Gamma(k)}, \label{ZS_x}
\end{equation}
where $k$ is the shape parameter and $x=L_i/L_n$, with $L_n$ being a number average length of the trajectory.  Observables are calculated with double averaging over conformations $\langle \ldots \rangle$ and over polydispersity $\overline{(\ldots)}$. Note that here the relative trajectory length is considered in the distribution and $L_n$ is considered as a length scale for all observables. 

In the framework of the continuous chain model, the contribution from excluded volume is considered to be small in comparison with the ideal chain; thus, the perturbation expansion with respect to it is considered. In general the gyration radius of any given topology can be presented in the form:
\begin{equation}
   Z = Z_0 \left(1 - u Z_u(\{L_i\},d)\right)
\end{equation}
here $Z_0$ is a partition function of an ideal chain, $u=u_0 (2\pi)^{-\frac{d}{2}} L_n^{2-\frac{d}{2}}$ a dimensionless coupling constant, and $Z_u(\{L_i\},d)$ a contribution from excluded volume. 

\subsection{Lattice Model and Pivot Algorithm}
Star polymer is considered as a set of $f$ self-avoiding walks (SAWs) on a simple cubic lattice that start from the core located at the origin. The core is a single point for stars with less than six arms (in this work $f=3$ and $f=5$), a square with a side of 1 for a star with under 16 arms (in this work $f=8$ and $f=13$), and a cube with a side of 2 for stars with a larger number of arms (in this work $f=20$). The length of arms ($N_i$) is chosen at random from the Shultz-Zimm distribution (\ref{SZ}) with $N_n=50$ and $k=1,1.5,2.5,5$ or $10$. 

All arms start as a straight line along one of the axes, with one at the core. A random arm then is chosen, followed by a selection of a random knot along it. Between that knot and the free end of the arm, a randomly chosen symmetry operation is performed. If the resulting operation is also a SAW, then the new conformation is accepted; otherwise, the old conformation is accounted for one more time\cite{Madras88,Clisby10}. First $20\sum_{i=1}^fN_i$ of all, such operations are used for relaxation procedures, and later $10^5$ steps are used to calculate conformation-averaged observables. 

\begin{figure}
    \centering
    \includegraphics[width=0.8\linewidth]{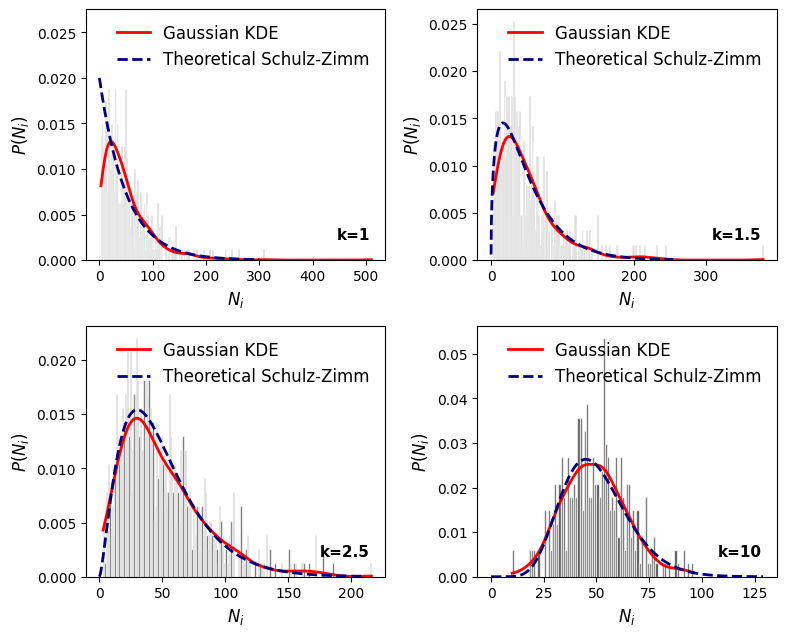}
    \caption{Distribution of the total number of monomers in an arm for different values of $k$ and fixed $f=3$. The grey bars are the sample distribution, the red solid line is a Gaussian Kernel Density Estimation obtained from the samples, and the dashed blue line is the Schulz–Zimm distribution}
    \label{dist_sampling}
\end{figure}

In order to sample the distribution adequately, a number of different stars are generated at random from the distribution. In cases of $k=1$ and $k=2$ in total we generate at least $200$ such stars (replicas), $k=5$ and $k=10$ we can get results with about a $100$ different star replica, as the distribution is closer to symmetric here, and for $k=2.5$ where the distribution is wide and asymmetric, we must generate at least $250$ stars. The probabilities of having an arm of a certain length in the sample are plotted in Figure \ref{dist_sampling} in grey bars. Based on these samples, we estimate the distribution using Gaussian kernel density estimation, noting that the resulting estimate closely follows the analytical distribution. Finally, all observables are averaged over both conformations and replicas. 

\subsection{Bead-Spring Model and Langevin Dynamics}

Moving from discrete space to continuous one, we consider a bead-spring model \cite{grest1987}. The beads are all considered to be of the same size with the diameter $\sigma$ and the same mass $m=1$. They are also connected into branches via springs that are finitely extensible and described by an FENE potential 
\begin{equation}
    V_{\text{FENE}}(r) = -\frac{1}{2} k r_0^2 \ln \left( 1 - \left(\frac{r}{r_0}\right)^2 \right)
\end{equation}
here $r$ is a distance between centers of beads $k=30\epsilon/\sigma^2$ is a spring constant, $\epsilon$ being the energy scale, and $r_0=1.5 \sigma$ a maximum length of the spring. All beads interact via Weeks–Chandler–Andersen (WCA) potential:
\begin{equation}
    V_{\text{WCA}}(r) = 4\epsilon \left[ \left(\frac{\sigma}{r}\right)^{12} - \left(\frac{\sigma}{r}\right)^6 + \frac{1}{4} \right] \theta\left(r_{cut}\sigma - r\right)
\end{equation}
here $theta$ is a Heaviside step function that cuts the potential at $r_{cut}=2^{1/6}\sigma$.

Langevin dynamics simulations are performed using the Large-scale Atomic/Molecular Massively Parallel Simulator (LAMMPS) \cite{lammps}. Within it the velocity-Verlet algorithm is used to solve Newton's equations with a Langevin dumping term with a coefficient $\zeta=m/(2\tau)$, where $\tau=\sqrt{m \sigma^2/\epsilon}$ is a time unit, added to keep the temperature $T$ constant at each iteration step $\Delta t =0.005\tau$.

Initial polymer conformations are built using relaxed conformations from the pivot algorithm, allowing us to speed up the simulation by starting from a relaxed conformation. Those molecules are placed into a cubic box with periodic boundary conditions along all axes. For each pair $k$, $f$ the simulation is run for at least $5 \cdot 10^7$ steps. With final averaging for each of the replicas done for at least $1000$ different conformations taken $10^4$ steps apart.

\subsection{Mesoscopic Coarse-Grained Model and Dissipative Particle Dynamics}

Finally, we use a mesoscopic coarse-grained model with explicit
solvent, employing the dissipative particle dynamics (DPD)
method~\cite{Groot1997}. Both polymer monomers and solvent
particles are modelled as soft spheres of equal size.
The length scale is given by the diameter of a soft sphere,
and the energy unit is $k_{\rm B}T=1$, where $k_{\rm B}$ is
the Boltzmann constant and $T$ is the temperature.
Each star polymer consists of $f$ linear arms attached to
a common central monomer. Neighbouring monomers are bonded
via harmonic springs.

The non-bonded force acting between two particles consists
of three contributions. The conservative force is responsible
for the soft repulsion between the particles, whereas the
dissipative force accounts for friction arising from their
relative motion. The random force represents thermal
fluctuations and, together with the dissipative force,
acts as a thermostat maintaining the prescribed temperature.

Following the parametrization of Groot and Warren~\cite{Groot1997},
the reduced number density of the system is set to $\rho^*=3$.
We consider the case of an athermal solvent, with the amplitude
of the conservative repulsive force set to $a=25$ for all
combinations of interacting particles.

In our DPD simulations, a replica is a star with a fixed set
of arm lengths $(N_1,\ldots,N_f)$.
For each pair $(f,k)$, we generated 100--250 candidate stars.
To limit the total computing time, we selected 12 of these
stars for DPD simulations of $3\times10^6$ steps each.

To generate a candidate star, we drew $f$ arm masses $M_i$ independently
from the Schulz--Zimm density $P(M)$ in Eq.\ref{SZ}. We expressed mass in
units of one monomer, so the mean of the continuous distribution was
$M_n=N_n=50$. The number of monomers in arm $i$ was $N_i=\lfloor M_i\rfloor$.
If any arm contained fewer than three monomers, we discarded the entire
set and drew all $f$ lengths again. For each $f$, we generated 200
accepted stars at each of $k=1$ and $1.5$, 250 at $k=2.5$, and 100 at
each of $k=5$ and $10$. We used the random seed 12345 to generate the
candidate stars.

To select the 12 replicas, we considered the full set of arm lengths in
each star. Since the lengths were drawn independently, their joint density
is the product of the single-arm densities. We used its logarithm,
\begin{equation}
	\ell = \sum_{i=1}^{f} \ln P(N_i),
\end{equation}
where $P(N_i)$ is the continuous density evaluated at the integer
length $N_i$. We sorted the stars from highest to lowest $\ell$ and selected the first
star, the last star, and ten stars in between. For a list of $n$ stars
numbered from 1, the selected ranks were
\begin{equation}
	r_j = 1 + \mathrm{round}\!\left[(n-1)
	\left(\frac{j}{11}\right)^{0.6}\right],
	\qquad j=0,\ldots,11.
\end{equation}
The ranks are more closely spaced towards the end of the list, so eight
of the 12 selected stars came from its lower-scoring half.

For each replica, the edge length of the cubic simulation box was at
least $1.75\,(N_{(1)}+N_{(2)})^{0.59}$, where $N_{(1)}$ and $N_{(2)}$
are the lengths of the longest and second-longest arms, respectively.
We discarded the first
$4\times10^5$ steps for equilibration and averaged each observable over
the remainder of the trajectory. The reported DPD value for each $(f,k)$
is the arithmetic mean of these 12 trajectory averages and thus
characterizes the selected set of stars.

\section{Results and Discussion}
\subsection{Gyration radius}

We start with the analytical approach of the continuous chain model and the calculation of the gyration radius ($R_g$) and corresponding size ratio ($g_c$). In terms of the continuous chain model, gyration radius is defined as:
\begin{equation}
    \overline{\langle R^2_g\rangle} = \int_0^{\infty} d\{L_i\}\frac{1}{\sum_{i}^f L_i} \left[\sum_{i,j=1}^f\int D\vec{r} \int_0^{L_i}\int_0^{L_j}\,ds\,dz (\vec{r}(s)-\vec{r}(z))^2 {\rm e}^{-H}\right]
\end{equation}
here $D\vec{r}$ denotes path integration, and $d{L_i}$ are $f$ integrations over $f$ arms in a star.

In the first order of perturbation theory the expression for the gyration radius in general form reads:
\begin{equation}
   \overline{\langle R^2_g\rangle} = \overline{\langle R^2_g\rangle_0} \left(1 - u \frac{\overline{B(\{L_i\},d)}}{\overline{\langle R^2_g\rangle_0 }}\right)
\end{equation}
here $\overline{\langle R^2_g\rangle_0}$ is the gyration radius of an ideal chain, that is, expression (\ref{rg}) averaged over all possible arm lengths, and $\overline{B(\{L_i\},d)}$ is the contribution from the excluded volume interaction, and the expression for $B(\{L_i\},d=3)$ is provided in the Appendix.  

Note that in order to receive values of the size ratio $g_c$ that can be quantitatively compared with simulations, we are using the Douglas-Freed approximation. Within it the ratio is defined as:
\begin{equation}
   g_c=\frac{\overline{\langle R_g^2 \rangle_{star,\,0}}}{\overline{\langle R_g^2 \rangle_{chain,\,0}}}\frac{1+\overline{\alpha(\{L_i\})_{star}}}{1+\overline{\alpha(\{L_i\})_{chain}}}
\end{equation}
where $\overline{\alpha(\{L_i\})}=\frac{3}{32}\overline{B(\{L_i\},d=3)}-\frac{1}{4}$.
\begin{figure}
    \centering
    \includegraphics[width=\linewidth]{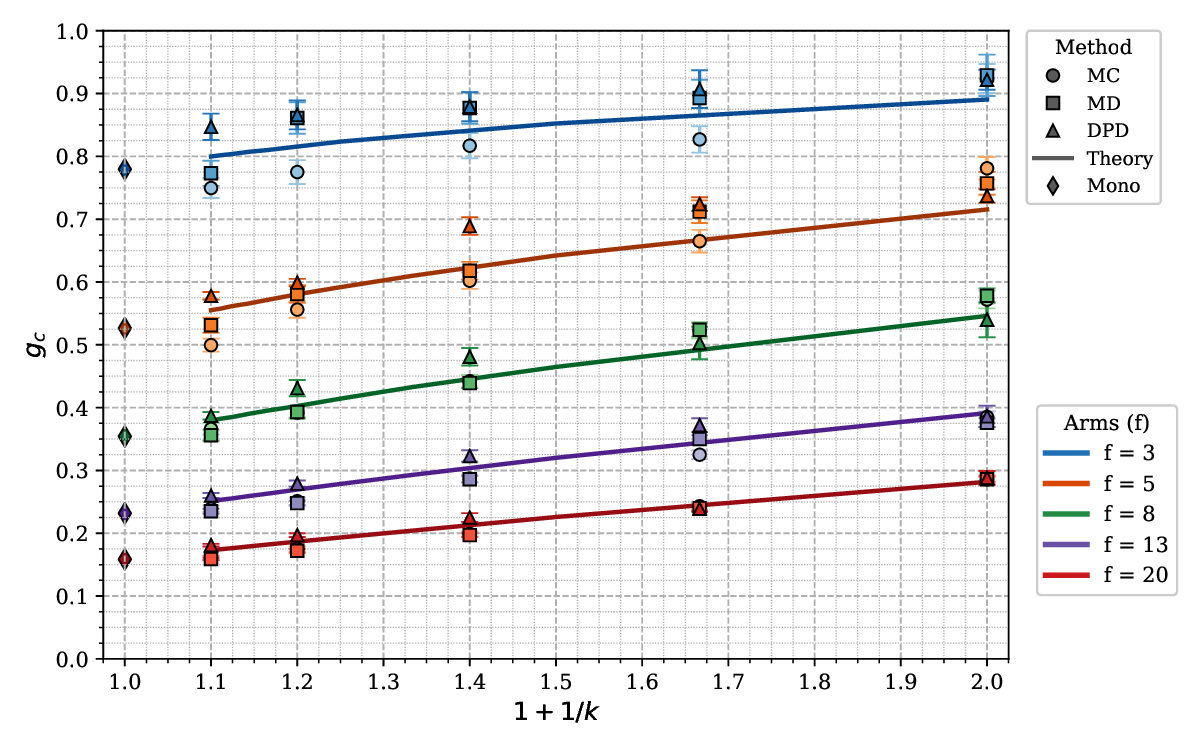}
    \caption{Size ratio $g_c$ for star-shaped polymer as a function of polydisperity index. The solid line shows analytical approximation, and the diamonds show the values for a monodisperse case; the circles show data from Monte Carlo simulations, the squares are for molecular dynamics, and the triangles are for dissipative particle dynamics.}
    \label{gc_plot}
\end{figure}

While calculation of the gyration radius as a function of different arm lengths is rather a straightforward process, the averaging over Zimm-Schultz distribution is a different question with complications including divergencies when $L_i\to 0$. In order to avoid this problem as well as dealing with the complicated equation, the averaging over the distribution is done numerically. For this purpose a set of $f$ values for a given $k$ are chosen from the distribution (\ref{ZS_x})  and the ratio is evaluated for those. The procedure is repeated for a $10^4$ of samples from which the average is calculated. The next batch of the same size is then added until a relative standard error of the mean is bigger than $10^{-4}$. A small program that conducts this calculation is provided on GitHub \cite{polydispercity_repo}.

\begin{figure}
    \centering
    \includegraphics[width=0.49\linewidth]{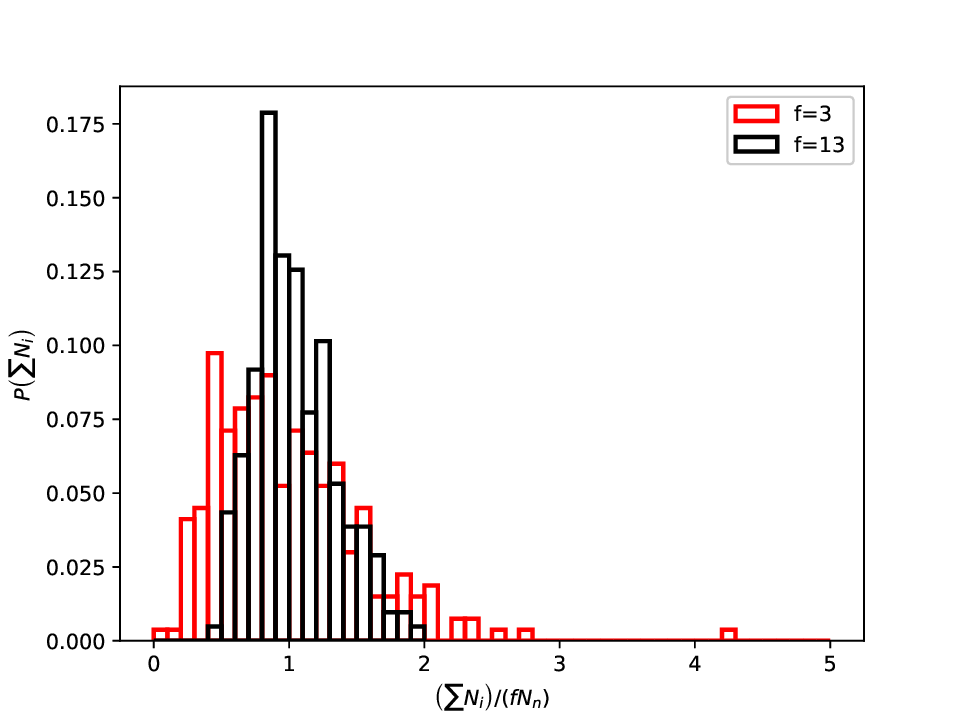}
    \includegraphics[width=0.49\linewidth]{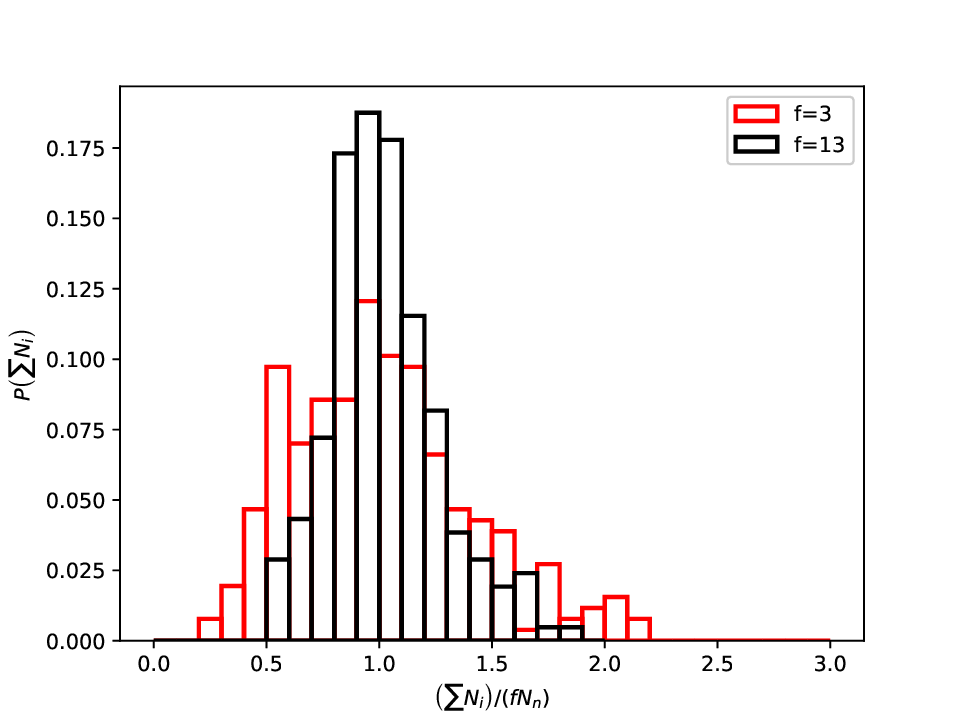}
    \caption{Distribution of the total number of monomers in a star for $k=1$ and $k=2.5$  normalized by a number of monomers of a monodisperse star with the same number of arms}
    \label{suppl}
\end{figure}

Analytical results are plotted in Figure \ref{gc_plot} and compared with numerical simulations from MC (circles), MD (squares), and DPD (triangles) methods for a number of different star-shaped polymers. We observe a consistent agreement from all considered methods; also, a higher deviation between the methods is observed for a smaller number of arms. This is due to the fact that the  star-shaped polymer with more arms has a narrower distribution of mass in the sample (see Fig. \ref{suppl}). However, the more arms there are, the stronger the size ratio is affected by polydispercity—a three-armed star with PDI=2 is only 14\% larger than a monodisperse one, but a star with $f=20$ arms is up to 78\% larger.

\subsection{Asphericity}
Reasonable agreement in the $g_c$ values across the different methods indicates that all simulation approaches capture the universal behavior expected in the scaling regime, consistent with the universality principle. This allows us to continue the discussion of other universal properties like shape characteristics. The latter are given by rotational invariants of the gyration tensor, such as asphericity:
\begin{equation}
\langle A_d\rangle=\frac{1}{d(d-1)}\left\langle\frac{{\rm Tr}\, \hat{\bf Q}^2 }{({\rm Tr}\, {\bf Q})^2} \right\rangle,\label{Ad}
\end{equation}
here $ {\bf Q}$ is the gyration tensor, and $\hat{ {\bf Q}}= {\bf Q}-\overline{\lambda}{\bf I}$ with $\overline{\lambda}$ denoting an average eigenvalue and ${\bf I}$ is a unity matrix. 
This property $A_d$ describes the deviation of a polymer shape from a spherical one for which it is zero ($A_d=0$) reaching its maximum value of one for completely stretched, rod-like conformation.
\cite{Aronovitz,Rudnick86}. For a linear chain it is $A_3=0.431$ \cite{Jagodzinski92} and is slowly decaying when the number of arms for monodisperse star-shaped polymers \cite{Bishop91}. 
\begin{figure}
    \centering
    \includegraphics[width=\linewidth]{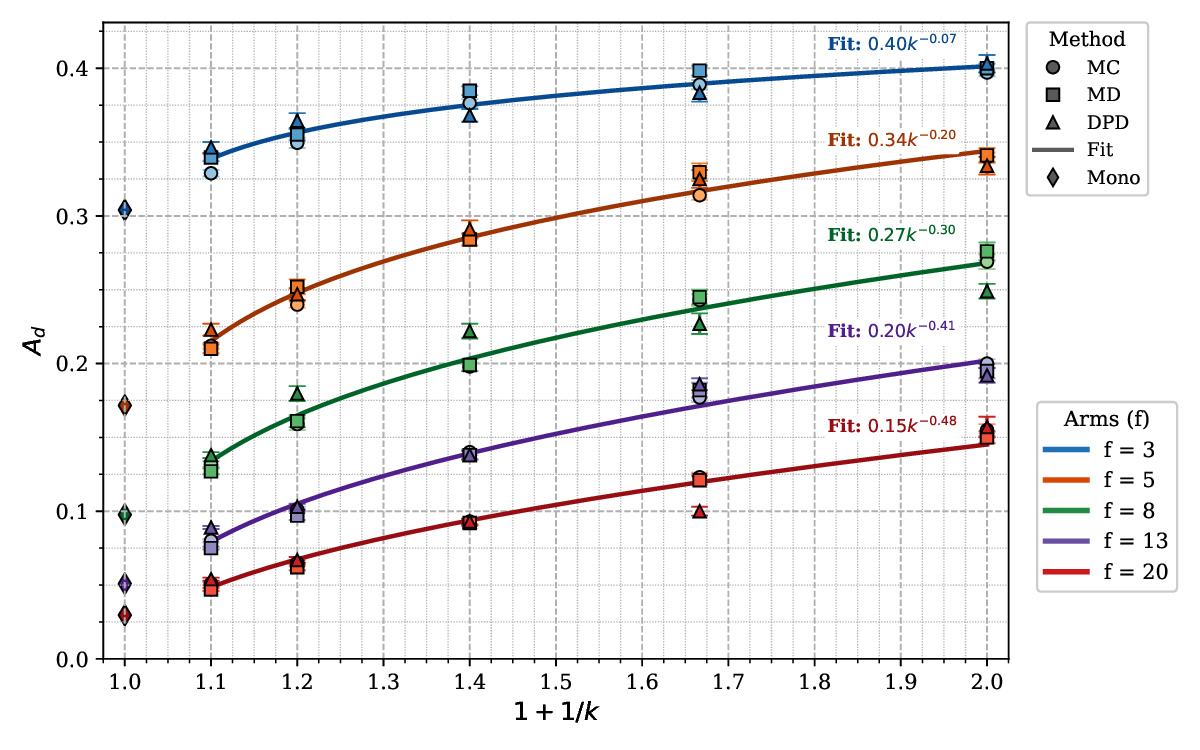}
    \caption{Asphericity $A_d$ for star-shaped polymer as a function of polydisperity index. Symbols are the same as in \ref{gc_plot}}
    \label{Ad_plot}
\end{figure}

Similarly to the case of size ratio, we consider asphericity averaged with the Zimm-Shultz distribution $\overline{\langle A_d\rangle}$. Results are provided in Figure \ref{Ad_plot}. Once again we observe an increase of the characteristic with the growing polydispersity; here, however, we see a much stronger influence, as for a star-shaped polymer with $f=20$ arms exhibiting a more than fivefold increase relative to the monodisperse case, as asphericity of a monodisperse star-shaped polymer $\overline{\langle A_d\rangle}(f=20,k=\infty)=0.0296$ and a polydisperse case it reaches $\overline{\langle A_d\rangle}(f=20,k=1)=0.155$. 

Note that we plot all the observables as a function of PDI, as it allows us to show the data for all cases on the finite x-axis; however, to study the behavior and calculate fitting, it is more convenient to use the Schulz–Zimm parameter $k$. For instance, the dependence of the asphericity on $k$ can be fitted with a simple power law (see Figure \ref{Ad_plot}). Here the fitting is done using the data points from all simulation methods without including data for monodisperse stars. From these fitting lines we can make two observations: one is that, as expected, the amplitude decreases non-linearly  with the increase of the number of arms, $f$ and the second is that the exponent is increasing non-linearly with the number of arms. It is interesting to note that when doing the fitting for each of the parameters as a function of $f$, the best fit is $a+b\ln{f}$ for both coefficient and exponent. Notably for a monodisperse star-shaped polymer, asphericity is decreasing with the number of arms $f$ according to the power law. From those we can conclude that asphericity has a monotonic dependence in each parameter, with a non-trivial combined behavior. 

\begin{figure}
    \centering
    \includegraphics[width=0.49\linewidth]{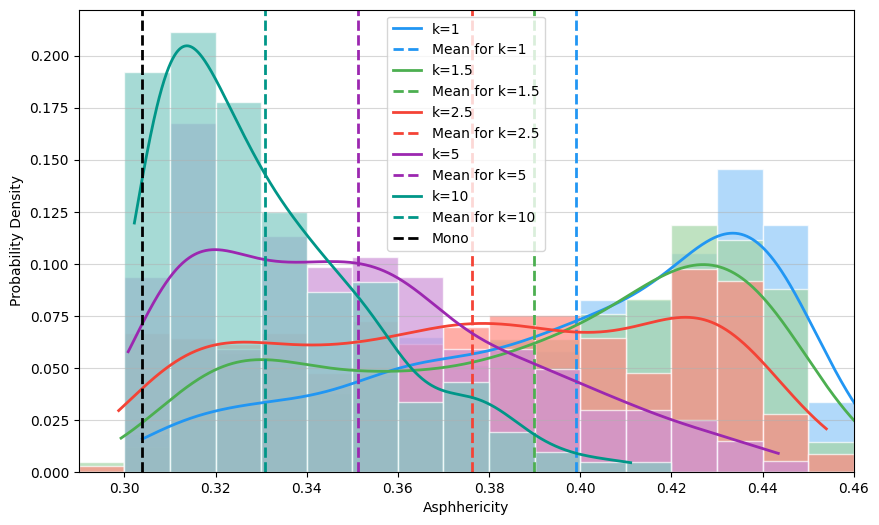}
    \includegraphics[width=0.49\linewidth]{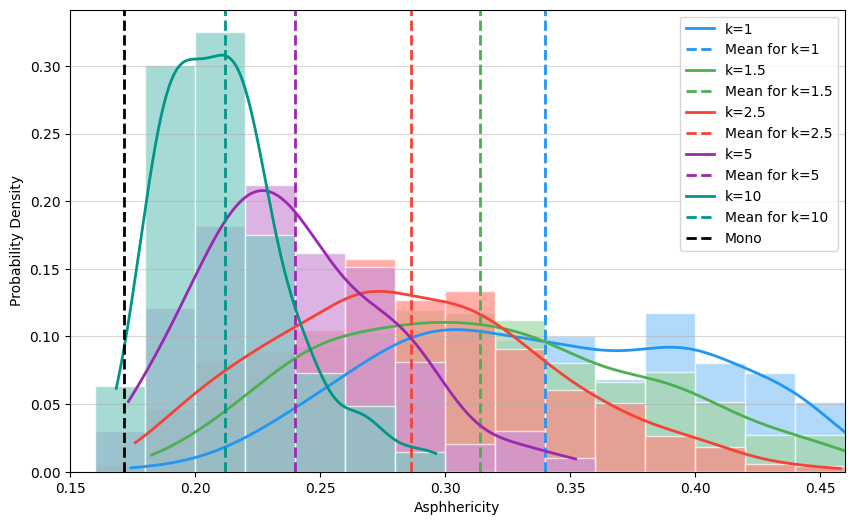}
    \includegraphics[width=0.49\linewidth]{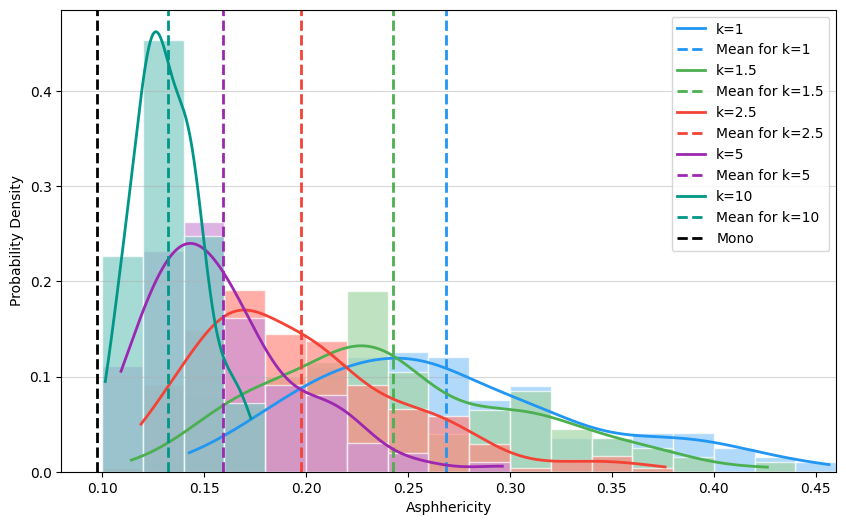}
    \includegraphics[width=0.49\linewidth]{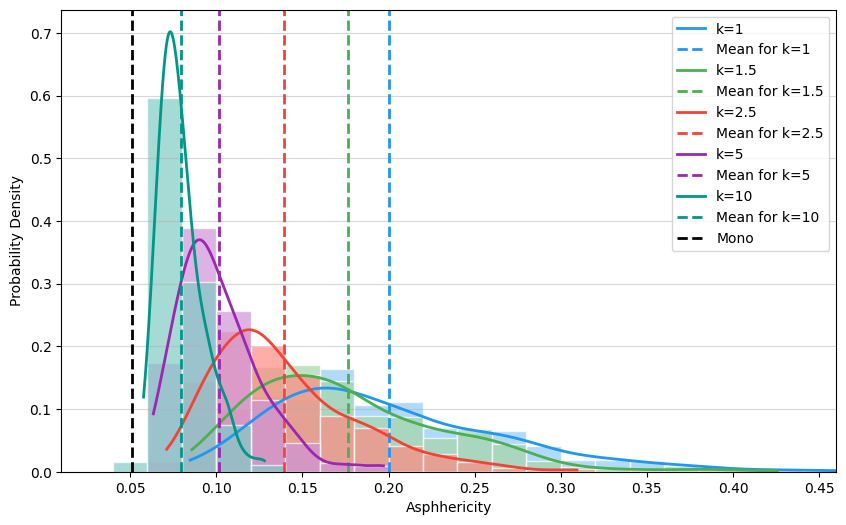}
    \caption{Distribution of asphericity $\langle A_d \rangle$ for star-shaped polymer. Bar plots are the sampling from simulations for different values of the Schulz–Zimm parameter $k$ and solid lines are Gaussian KDE calculated from those samples. Each panel is for a different number of arms}
    \label{Ad_dist}
\end{figure}

So far we talked about the mean values of asphericity; however, another important point is to talk about how this characteristic is distributed with respect to different samples (pre-averaging over Zimm-Shultz distribution), as different values of $k$ the distributions of arms are quite different. Thus, we plot the distribution of $\langle A_d\rangle$ for different numbers of arms in Figure \ref{Ad_dist}. In all considered cases, as expected, the distribution is getting narrower, and its maximum moves towards the lower values as the $k$ parameter increases. A more interesting observation is that as the number of arms increases, the distributions that correspond to small values of $k$ are sifting from being right skewed to the left one while also becoming broader.
\section{Conclusions}

The present work is dedicated to the investigation of the influence of arm-length polydispersity on the conformational properties of star-shaped polymers. In particular, we examine how it affects universal observables such as size ratio $g_c$ and shape characteristics, in particular asphericity. The arm lengths considered are sampled from the Schulz–Zimm distribution. It aims to expand the research of branched and hyperbranched monodisperse polymers\cite{Douglas84,Snow,DB,Kaluzhniy22,Kalyuzhnyi2019}. For this precise reason, a combination of methods from previous research is used in this one, as they were successful in those cases.  

The methods used include an analytical approach of the continuous chain model that describes polymer at a scaling limit of infinitely long chains, effectively treating monomer as a point on a trajectory, and three numerical methods: molecular dynamics simulations (each bead can be considered as a Kuhn segment), lattice Monte Carlo (each step more or less corresponding to a persistence length), and dissipative particle dynamics (each bead corresponding to a chunk of a chain). This selection allows us to test the approach to calculation of the parameters across different coarse-graining approaches as well as different interaction potentials, from delta-like to soft repulsion.  

We find that the presence of polydispersity leads to an increase in the value of both size and shape observables, indicating conformations with a larger relative size and a more asymmetric shape than those found for a monodisperse star. The observed effects are stronger in cases of stars with a larger number of arms. It is also important to point out that asphericity is affected more strongly than the size ratio. Also, increasing the number of arms leads to narrowing of the  distribution of the total number of monomers in a given star (molecular weight), whereas the distribution of conformation-averaged asphericities becomes wider. It is also important to point out that the core observations are consistent across all considered methods, indicating that the universality principle holds for polydisperse polymers as well.

While this study establishes the viability of the approach as well as the non-trivial influence of polydispersity of star polymers, further research is needed to understand this area, including the study of other architectures, conformational transitions, hydrodynamic properties, and more. Some of those will be addressed in follow-up studies.

\section*{Appendix}

\begin{figure}
\begin{center}
\includegraphics[width=0.7\textwidth]{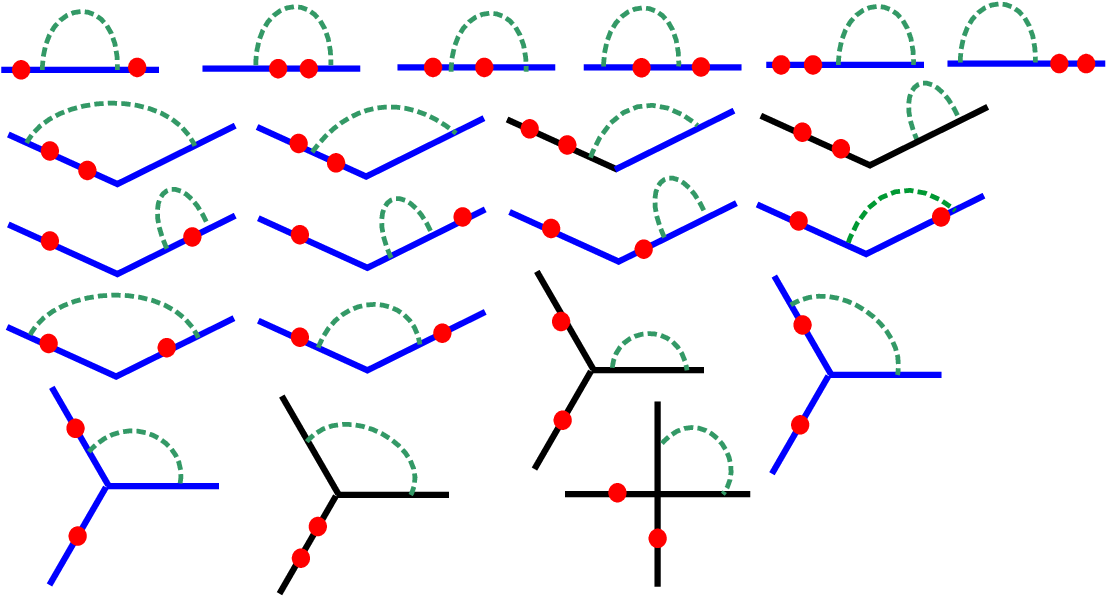}
\caption{ \label{Snow_D_1l} Diagrammatic presentation of the contributions to the gyration radius in one-loop approximation, i.e., with excluded volume interactions included. The solid lines denote polymer trajectories, the red bullets denote restriction points, and the dashed lines represent two-point excluded volume interactions.}
\end{center}
\end{figure}

The mean-square radius of gyration of a star-shaped polymer with different arm lengths  in the continuous chain model  is defined by 
\begin{eqnarray}
&&\langle {R^2_{g}}\rangle_H = \frac{1}{(\sum_{i=1}^{f} L_i)^2} \times \nonumber \\
&&\times \sum_{i,j=1}^{f}\int_0^{L_i}\int_0^{L_j} ds_1\,ds_2 \langle(\vec{r}_i(s_2)-\vec{r}_j(s_1))^2\rangle.
\end{eqnarray}
Here  $\langle \ldots \rangle_H$ denotes averaging with the Hamiltonian of Eq.~(\ref{H}) 
The calculation of the mean-square distance between any two points along the trajectories (so-called restriction points $s_1$ and $s_2$) is given by the expression:
\begin{eqnarray}
&&\langle(\vec{r}_i(s_2)-\vec{r}_j(s_1))^2\rangle_H = - 2 \frac{d}{d|\vec{k}|^2}\xi(\vec{k})_{\vec{k}=0},\nonumber\\
&&\xi(\vec{k})\equiv\langle{\rm e}^{-\iota\vec{k}(\vec{r}_i(s_2)-\vec{r}_j(s_1))}\rangle_H.
\end{eqnarray}
The calculations themselves are performed using  a path integration approach to evaluate $\xi(\vec{k})$ by applying perturbation theory expansions, similar to how it was performed for the partition function. For more details, see \cite{Haydukivska22}. The diagrammatic presentation is displayed in Fig.~\ref{Snow_D_1l} and is used to express the terms that are contributing to the gyration radius in the first order of the perturbation theory expansion.
Unlike in the case of monodisperse polymers, where each of the diagrams comes with a corresponding combinatorial pre-factor, here the diagrams (see Fig. \ref{Snow_D_1l} first row) that contain only one chain are considered for each $L_i$, the diagrams that contain two arms have to be considered for all possible $L_i,\,L_j$ pairs, and finally the diagrams involving three arms are considered for all triplets ($L_i,\,L_j,\,L_k$). Note that the last diagram as well as all diagrams denoted with solid black lines do not contribute to the final expression for the gyration radius, as they are a part of $Z\langle R_g^2 \rangle_{star,\,0}$ types of contributions and get canceled. For more details, please see the appendix to the Ref. \cite{Haydukivska24}. 

For example, the non-zero contribution of the first non-trivial diagram involving 3 arms is:
\begin{equation}
    D=(4L_k((-16L_i^{5/2} - L_j^{5/2})\sqrt{L_i + L_j} + 16L_i^3 + 8L_i^2*L_j - 2L_j^2L_i + L_j^3))/(45\sqrt{L_i + L_j})
\end{equation}
Note that it is not symmetric in variables and thus has to be rewritten for all possible permutations, $L_i,\,L_j,\,L_k$ and the same goes for the second non-trivial diagram as well. Thus the final contribution from diagrams involving 3 arms will read:
\begin{eqnarray}
&&D(L_i,L_j,L_k)=-\frac{116\,L_k\sqrt{L_i + L_j}\,(L_i - L_j)^2}{45} - \frac{116\,L_i\sqrt{L_j + L_k}\,(L_j - L_k)^2}{45} - \frac{116\,L_j\sqrt{L_i + L_k}\,(L_i - L_k)^2}{45} \\\nonumber
&&- \frac{404\,L_i L_j L_k\left(\sqrt{L_i + L_j} + \sqrt{L_j + L_k} + \sqrt{L_i + L_k}\right)}{45} + \frac{116(L_j + L_k)L_i^{5/2}}{45} + \frac{116(L_i + L_k)L_j^{5/2}}{45}\\\nonumber
&&+ \frac{116\,L_k^{5/2}(L_i + L_j)}{45} + \frac{64\,L_i L_k L_j^{3/2}}{9} + \frac{64\,L_j L_k L_i^{3/2}}{9} + \frac{64\,L_i L_j L_k^{3/2}}{9}
\end{eqnarray}
and the expression for the contribution of all diagrams will read:
\begin{eqnarray}
B(\{L_i\})=\left(-\frac{67}{315}\sum_{i=1}^f L^3_i + \frac{67}{315}\sum_{1 \le i < j \le f} \left((L_j+L_i)^{7/2}-L_i^{7/2}-L_j^{7/2}\right) +\sum_{1 \le i < j < k\le f} D(L_i,L_j,L_k)\right)\left(\sum_{i=1}^f L_i\right)^{-2}
\end{eqnarray}

\bibliographystyle{unsrt}
\bibliography{poly}
\end{document}